\documentclass[11pt,a4paper]{article}
\usepackage[T1]{fontenc}
\usepackage[utf8]{inputenc}
\usepackage{lmodern}
\usepackage[margin=2.55cm]{geometry}
\usepackage{amsmath,amssymb,bm}
\usepackage{graphicx}
\usepackage{booktabs}
\usepackage{array}
\usepackage{microtype}
\usepackage{xcolor}
\usepackage{hyperref}
\usepackage[numbers,sort&compress]{natbib}
\hypersetup{colorlinks=true,linkcolor=blue,citecolor=blue,urlcolor=blue}

\title{Ultracold atoms as analogue quantum simulators of nuclear many-body dynamics}
\author{M. Kabirnezhad\\\small University of Oxford, Department of Physics, Oxford OX1 3RH, United Kingdom\\\small minoo.kabirnezhad@physics.ox.ac.uk}
\date{\today}

\begin{document}
\maketitle
\begin{abstract}
The interpretation of neutrino-nucleus scattering requires an understanding not only of how a nuclear many-body system responds to an external probe, but also of how the resulting excitation evolves into observable final states. Although nuclear theory has developed increasingly sophisticated descriptions of response functions and reaction mechanisms, the intermediate real-time evolution remains difficult to access directly. Strongly interacting ultracold Fermi gases offer a complementary perspective: their interactions, perturbations and observables can be controlled in regimes that share selected universal features with dilute neutron matter. Here I examine the established atomic-nuclear connections and the experimental and theoretical tools available to probe dynamical responses. I identify quantitative comparisons of density and spin responses as a first test of the correspondence and propose time-resolved studies of how probe-induced, in-medium excitations propagate, redistribute their strength and may emerge as freely propagating particles. This long-term objective provides a microscopic perspective on the origin of observable nuclear final states, while also motivating tests of factorisation and the approximations used to describe final-state interactions. A two-direction roadmap combines progressively richer Hamiltonians with increasingly neutrino-relevant probes and observables.
\end{abstract}

\section{Introduction: The hidden dynamics of neutrino–nucleus interactions}

Neutrino oscillation experiments infer the properties of incident neutrinos from particles produced in interactions with nuclear targets. Accurately describing neutrino-nucleus scattering is therefore essential for precision oscillation measurements and remains a major challenge for neutrino physics \citep{Furmanski:2026arq,AlvarezRuso2018, Benhar2017}. The weak probe interacts with a strongly correlated nuclear many-body system, and the observed final state reflects both the initial nuclear response and the subsequent evolution of the excited system. Nuclear many-body theory has made substantial progress in calculating inclusive response functions, which characterise the excitation strength of the nucleus at a given energy and momentum transfer. However, predicting exclusive hadronic final states remains considerably more challenging, often requiring substantial approximations to describe the complex many-body dynamics following the initial interaction, including final-state interactions (FSI). A fully microscopic, first-principles description of the complete real-time evolution, from the initial nuclear excitation to the emergence of observable outgoing particles, remains computationally formidable.

The initial weak interaction can create a superposition of correlated particle–hole configurations, dressed quasiparticle excitations and collective modes. Their subsequent evolution involves propagation, scattering, energy redistribution and coupling to particle-emission channels, ultimately shaping the particles that emerge from the nucleus. Yet neutrino scattering experiments measure the outgoing reaction products rather than the intermediate many-body evolution within the nuclear medium. Understanding how these initially excited, correlated many-body states evolve into observable final-state particles therefore represents a fundamental challenge, both theoretically and experimentally.

To make nuclear reaction calculations tractable, theoretical approaches often introduce approximations that separate different aspects of the reaction. In particular, factorisation schemes \cite{Furmanski:2026arq, Andreoli:2021cxo, Pastore:2019urn} seek to separate the initial probe interaction from subsequent nuclear dynamics, while FSI are commonly described using effective potentials, transport approaches or semiclassical intranuclear cascades. Although these methods have achieved considerable success within their respective domains of validity, their underlying assumptions are not always well understood at the microscopic level. When does an initially correlated many-body excitation admit a description in terms of identifiable propagating particles? How do coherence, correlations and quasiparticle dressing influence their propagation and eventual emergence from the medium? Under what conditions can the initial excitation and subsequent evolution be approximately factorised, and when does a semiclassical description of FSI become reliable? Addressing these questions requires a deeper understanding of the underlying quantum many-body dynamics.

Digital quantum computing offers a promising long-term route to simulating such real-time many-body dynamics, but applications to realistic nuclear systems remain limited by the number and quality of available qubits, circuit depths and the resources required for quantum error correction \cite{Roggero:2019myu}. Analogue quantum simulation offers a complementary approach, in which a controllable quantum many-body system evolves directly under an engineered Hamiltonian, without requiring its dynamics to be encoded into sequences of quantum gates. Ultracold Fermi gases are particularly promising in this context, as they already provide access to strongly interacting many-body systems with tunable interactions and measurable dynamical responses. These capabilities offer an opportunity to investigate selected aspects of nuclear many-body evolution using existing experimental platforms, while more general digital quantum simulations continue to develop.

Despite these experimental advantages, the connection between ultracold atoms and nuclear physics is not immediately obvious. Atomic and nuclear systems differ by many orders of magnitude in their characteristic energy, length and time scales. Yet both nuclei and ultracold Fermi gases obey Fermi-Dirac statistics and the Pauli exclusion principle, giving rise to common features such as Fermi motion, Pauli blocking, particle-hole excitations and many-body correlations. More remarkably, strongly interacting fermionic systems can exhibit universal behaviour, in which certain properties depend primarily on dimensionless parameters rather than absolute microscopic scales. This possibility is supported by theoretical studies establishing important connections between dilute neutron matter and ultracold Fermi gases, particularly in their equilibrium properties \citep{GezerlisCarlson2008,GezerlisCarlson2010,Carlson2012,Carlson:2014vla,  Horikoshi2019}. This Perspective proposes to build on these connections by exploring whether they extend to dynamical responses and real-time many-body evolution. The central opportunity is to use a highly controllable quantum system to investigate the dynamics of another quantum many-body system that cannot itself be prepared, tuned, perturbed and observed with comparable control. By exploiting the ability to manipulate interactions, density and confinement in ultracold atomic systems, I aim to establish the validity and limitations of this correspondence and investigate selected aspects of nuclear many-body dynamics that are otherwise difficult to access.

Building on this foundation, I propose a research programme that progresses from quantitative benchmarks of dynamical responses to the investigation of real-time many-body evolution. The first step is to compare density and spin response functions measured in ultracold Fermi gases with corresponding calculations for dilute neutron matter using Quantum Monte Carlo (QMC) methods \cite{Pastore:2019urn, Andreoli:2024ovl}. These comparisons would test whether the similarities established for equilibrium properties persist in dynamical observables and identify the regimes in which the correspondence holds. The longer-term objective is to prepare controlled excitations in strongly interacting atomic Fermi gases and follow their subsequent evolution in real time, investigating how correlated in-medium excitations propagate, redistribute energy and connect to freely propagating, observable particles.

By providing access to selected aspects of this intermediate evolution, analogue quantum simulations could offer new insight into the microscopic dynamics underlying nuclear FSI and the validity of factorisation approximations. In particular, they could help investigate how particle-like propagation and effective descriptions of rescattering emerge from correlated quantum many-body dynamics, and under what conditions these approximations become reliable. The aim is not to reproduce a complete neutrino-nucleus reaction in an atomic gas, but to establish which aspects of the evolution from initial excitation to observable final-state particles can be meaningfully connected across atomic and nuclear systems.

\section{Universality and the atomic-nuclear correspondence}

Strongly interacting fermionic systems can exhibit universal behaviour when their properties are expressed in terms of characteristic many-body scales rather than absolute energies and distances. For a two-component Fermi system, these scales are set by the Fermi momentum \(k_F\) and Fermi energy \(E_F=\hbar^2k_F^2/(2m)\). The interaction regime can be characterised by dimensionless parameters such as \(1/(k_Fa)\) and \(k_Fr_e\), where \(a\) and \(r_e\) are the two-body scattering length and effective range, respectively. Of particular interest is the \emph{near-unitary regime}, characterised by a scattering length much larger than the interparticle spacing, \(|k_Fa|\gg 1\), and sufficiently small effective-range effects. In this regime, strongly interacting fermionic systems can exhibit approximately universal behaviour, with properties that depend only weakly on the microscopic details of their interactions. Together with the dimensionless momentum and energy transfers, \(q/k_F\) and \(\hbar\omega/E_F\), these parameters provide a common framework for comparing the many-body behaviour of atomic and nuclear systems. Of particular interest is the regime in which the momentum transfer is comparable to the Fermi momentum, $q/k_F \sim \mathcal{O}(1)$, where many-body correlations and interactions can play an important role in shaping the response.

Dilute neutron matter offers a particularly promising starting point for establishing the atomic-nuclear correspondence. Its exceptionally large neutron-neutron scattering length places it close to the unitary regime over a range of low densities, where the scattering length is large compared with the interparticle spacing and finite-range effects remain relatively small. Quantum Monte Carlo (QMC) studies have demonstrated important similarities with strongly interacting ultracold Fermi gases in equilibrium properties, including the equation of state and pairing correlations, while also revealing the role of finite-range interactions \citep{GezerlisCarlson2008,GezerlisCarlson2010,Carlson2012,Carlson:2014vla}. Experimentally, Bragg spectroscopy provides access to the dynamical density and spin responses of ultracold Fermi gases by transferring controlled momentum and energy to the system. Hoinka and collaborators demonstrated such measurements near unitarity, revealing spectral features associated with many-body correlations and pairing \citep{Hoinka2012}. QMC methods offer a complementary theoretical framework for investigating the corresponding responses of dilute neutron matter, including spin-dependent excitations relevant to weak interactions \citep{Carlson2012,Shen2013}.

Together, these developments motivate a quantitative comparison of the dynamical density and spin responses of ultracold Fermi gases and dilute neutron matter. By expressing measured and calculated spectra in common dimensionless variables and accounting for differences in interaction parameters, temperature and response definitions, such comparisons could test whether the established equilibrium correspondence extends to dynamical observables. Particular attention would be given to spectral features such as peak positions, widths and integrated strengths, as well as their dependence on interaction parameters. Identifying features that exhibit universal scaling or remain robust across different interaction regimes would help establish the domain of validity of the atomic-nuclear correspondence.

These benchmarks would provide a foundation for investigating the real-time evolution of controlled excitations in strongly interacting fermionic systems. While dynamical response functions characterise the excitation spectrum, time-resolved measurements could reveal how excitations propagate, develop correlations and redistribute energy within the medium. This would extend the programme from comparing excitation spectra towards investigating the many-body evolution connecting initial nuclear excitations to observable final-state particles.

\section{ From response functions to real-time many-body evolution}

Establishing a correspondence between the dynamical responses of ultracold Fermi gases and dilute neutron matter would provide a foundation for exploring a more ambitious question: how do excitations created within a strongly interacting fermionic system evolve over time? In neutrino-nucleus scattering, the initial weak interaction excites a correlated many-body state whose subsequent evolution involves propagation, interactions and redistribution of energy and momentum, eventually shaping the observable final state. While dynamical response functions characterise the excitation spectrum of the system, ultracold atomic experiments offer the possibility of preparing controlled excitations and directly investigating their spatial and temporal evolution. This could provide a complementary perspective on the many-body dynamics that remain difficult to resolve in nuclear scattering experiments.

A possible experimental approach is to prepare a strongly interacting ultracold Fermi gas and introduce a controlled density- or spin-dependent perturbation. Bragg spectroscopy provides a means of transferring well-defined momentum and energy to the system, while spatially localised perturbations offer the opportunity to investigate how an initially confined disturbance spreads through the interacting medium. Combining spatial and momentum selectivity could provide further control over the initial excitation, subject to the trade-off between localisation and momentum resolution. Following the perturbation, time-resolved measurements of density, spin distributions and correlations could reveal how the excitation propagates, develops correlations and redistributes energy. Experimental advances in the preparation and observation of local excitations in ultracold fermionic systems provide a promising foundation for developing such approaches \citep{Vijayan2020}.

A central objective is to understand how the character of an excitation changes during its evolution. The initial perturbation may create a superposition of correlated particle-hole configurations, dressed quasiparticles and collective modes, whose subsequent dynamics are governed by interactions within the medium. Depending on the interaction regime and excitation energy, these states may exhibit coherent propagation, scattering and redistribution among different excitation channels. In a suitable experimental geometry, it may also be possible to investigate how in-medium excitations connect to atoms that escape the interacting region and propagate freely. By combining measurements of the evolving many-body system with observables sensitive to escaping particles, analogue quantum simulations could offer insight into the dynamical connection between initially correlated excitations and observable final states.

This evolution is closely related to the theoretical approximations used to describe FSI in nuclear reactions. Conventional approaches often separate the initial excitation from subsequent particle propagation and rescattering, although both arise from a continuous quantum many-body process. A controllable atomic system could provide an opportunity to investigate when such a separation becomes a useful approximation and how effective descriptions of particle-like propagation emerge from the underlying correlated dynamics. By varying the interaction strength, momentum transfer and spatial extent of the initial perturbation, one could examine the roles of coherence, correlations and scattering in determining the subsequent evolution. Comparisons with microscopic calculations and simplified transport descriptions for the same atomic system could help identify the conditions under which factorisation and semiclassical approximations become reliable.

The broader objective is to identify dynamical features that can be meaningfully connected to nuclear many-body physics. Quantities such as excitation propagation, relaxation and the redistribution of correlations may exhibit universal or robust behaviour when expressed in appropriate dimensionless units. Establishing these connections would require comparisons with corresponding nuclear-matter calculations, building on the dynamical benchmarks discussed in the preceding section. In this way, analogue quantum simulation could progress from testing similarities in excitation spectra to investigating the microscopic processes that connect an initial many-body excitation to observable outgoing particles, providing new insight into the physical foundations of nuclear reaction models.

\section{Outlook: Towards quantum simulation of nuclear many-body dynamics}

The programme outlined in this Perspective offers a new approach to investigating strongly interacting nuclear many-body dynamics through controllable ultracold fermionic systems. Its development can proceed along two complementary directions. The first is to increase the realism of the atomic Hamiltonian, beginning with strongly interacting two-component Fermi gases and progressively incorporating features relevant to nuclear matter, such as finite-range interactions, additional internal degrees of freedom and more complex interaction structures. Recent experiments have demonstrated the ability to engineer long-range interactions in ultracold atomic systems \citep{Helson2023,PhysRevX.15.021089,PhysRevA.111.L051303}, illustrating the growing experimental control over many-body Hamiltonians. By systematically varying these ingredients, it would be possible to investigate which aspects of the many-body response and evolution remain universal or robust, and which depend on the microscopic details of the interactions.

The second direction is to develop increasingly sophisticated probes and observables that more closely reflect neutrino-nucleus interactions. In the leading nonrelativistic limit, the vector charge and spatial axial current couple to density-like and spin-like nuclear operators, respectively, with isospin structures determined by the weak interaction channel. This motivates the initial focus on the corresponding density and spin responses of a two-component Fermi gas. A longer-term objective is to engineer perturbations that progressively approximate selected operator structures of the weak current. Helicity-amplitude formulations developed in previous work \citep{Kabirnezhad2018,Kabirnezhad2020,Kabirnezhad2023,Kabirnezhad2026} provide a systematic framework for organising more complex relativistic current contributions and could help guide the identification and experimental implementation of corresponding operators in ultracold atomic systems. Combined with increasingly realistic atomic Hamiltonians, these developments would enable systematic investigations of which dynamical observables remain robust across differences in microscopic interactions and excitation mechanisms.

In parallel, the experimental programme would progress from measurements of dynamical density and spin responses towards controlled localised excitations and time-resolved observations of their propagation, correlations and energy redistribution. A longer-term goal is to investigate how excitations initially embedded in a strongly interacting medium evolve and connect to freely propagating particles, providing insight into the emergence of particle-like behaviour and the microscopic processes underlying nuclear final-state interactions. Such studies could also help establish the conditions under which factorisation and effective semiclassical descriptions become reliable approximations to the underlying quantum many-body evolution.

These two directions can develop independently while progressively converging towards a more realistic correspondence between atomic and nuclear systems. Even relatively simple atomic systems may reveal important dynamical mechanisms, while increasingly realistic Hamiltonians and perturbations would allow their relevance to nuclear matter to be tested systematically. The objective is not necessarily to reproduce every detail of a nuclear reaction, but to establish quantitative connections between the two systems and identify dynamical observables that remain meaningful across their different microscopic descriptions.

The broader vision is to establish a new connection between atomic and nuclear physics, in which one quantum many-body system serves as an experimentally controllable analogue of another. Unlike digital quantum simulation, which requires encoding many-body dynamics into quantum circuits and remains constrained by current hardware capabilities, analogue quantum simulation exploits the natural evolution of an engineered quantum system. It therefore offers a complementary route to exploring complex many-body dynamics, potentially providing experimental insights well before realistic digital quantum simulations become feasible. By extending the established correspondence between ultracold Fermi gases and dilute neutron matter beyond equilibrium properties, this programme could open a new experimental perspective on nuclear reactions and, more broadly, demonstrate how one controllable quantum many-body system can be used to reveal the hidden dynamics of another.

\section*{Acknowledgements}
The author would like to thank Andrew Daley, Robert Smith,
Alessandro Roggero, Joseph Carlson, Saori Pastore, Gabriel Perdue and Daniela Bortoletto
 for valuable discussions and insightful
comments that have helped shape the research directions
outlined in this Perspective. The author gratefully
acknowledges financial support from the Royal Society
through a University Research Fellowship.%\draftnote{Add acknowledgements and funding statement after checking institutional and collaborator requirements.}

\bibliographystyle{unsrtnat}
\bibliography{references}

@article{Benhar2017,author={Benhar, O. and Huber, P. and Mariani, C. and Meloni, D.},title={Neutrino--nucleus interactions and the determination of oscillation parameters},journal={Physics Reports},volume={700},pages={1--47},year={2017}}

@article{AlvarezRuso2018,author={Alvarez-Ruso, L. and others},title={NuSTEC White Paper: Status and challenges of neutrino--nucleus scattering},journal={Progress in Particle and Nuclear Physics},volume={100},pages={1--68},year={2018}}

@article{Furmanski:2026arq,
    author = {Furmanski, A. P. and others},
    title = {NuSTEC Review: Current Experimental and Theoretical Challenges of Neutrino-Nucleus Scattering},
    journal= {arXiv:2611.10465 [hep-ex]},
    year = {2026}}

@article{GezerlisCarlson2008,author={Gezerlis, A. and Carlson, J.},title={Strongly paired fermions: Cold atoms and neutron matter},journal={Physical Review C},volume={77},pages={032801(R)},year={2008}}

@article{GezerlisCarlson2010,author={Gezerlis, A. and Carlson, J.},title={Low-density neutron matter},journal={Physical Review C},volume={81},pages={025803},year={2010}}

@article{Carlson2012,author={Carlson, J. and Gandolfi, S. and Gezerlis, A.},title={Quantum Monte Carlo approaches to nuclear and atomic physics},journal={Progress of Theoretical and Experimental Physics},volume={2012},pages={01A209},year={2012}}

@article{Carlson:2014vla,
    author = "Carlson, J. and Gandolfi, S. and Pederiva, F. and Pieper, Steven C. and Schiavilla, R. and Schmidt, K. E. and Wiringa, R. B.",
    title = "{Quantum Monte Carlo methods for nuclear physics}",
    eprint = "1412.3081",
    archivePrefix = "arXiv",
    primaryClass = "nucl-th",
    reportNumber = "LA-UR-14-29251, JLAB-THY-14-1989, LA-UR-14-29251",
    doi = "10.1103/RevModPhys.87.1067",
    journal = "Rev. Mod. Phys.",
    volume = "87",
    pages = "1067",
    year = "2015"
}

@article{Horikoshi2019,author={Horikoshi, M. and Kuwata-Gonokami, M.},title={Cold Atom Quantum Simulator for Dilute Neutron Matter},journal={International Journal of Modern Physics E},volume={28},pages={1930001},year={2019}}

@article{Hoinka2012,author={Hoinka, S. and Lingham, M. and Delehaye, M. and Vale, C. J.},title={Dynamic spin response of a strongly interacting Fermi gas},journal={Physical Review Letters},volume={109},pages={050403},year={2012}}

@article{Shen2013,author={Shen, G. and Gandolfi, S. and Reddy, S. and Carlson, J.},title={Spin response and neutrino emissivity of dense neutron matter},journal={Physical Review C},volume={87},pages={025802},year={2013}}

@article{Kabirnezhad2018,author={Kabirnezhad, M.},title={Single pion production in neutrino-nucleon interactions},journal={Physical Review D},volume={97},pages={013002},year={2018},doi={10.1103/PhysRevD.97.013002}}

@article{Kabirnezhad2020,author={Kabirnezhad, M.},title={Single pion production in electron-nucleon interactions},journal={Physical Review D},volume={102},pages={053009},year={2020},doi={10.1103/PhysRevD.102.053009}}

@article{Kabirnezhad2023,author={Kabirnezhad, M.},title={Single-pion production in electron-proton interactions},journal={Physical Review C},volume={107},pages={025502},year={2023},doi={10.1103/PhysRevC.107.025502}}

@article{Kabirnezhad2026,author={Kabirnezhad, M.},title={Single pion production off free nucleons: Analysis of photon-, electron-, pion-, and neutrino-induced processes},journal={Physical Review D},volume={114},pages={053009},year={2026},doi={10.1103/3rbk-gt2p}}

@article{Vijayan2020,author={Vijayan, J. and others},title={Time-resolved observation of spin-charge deconfinement in fermionic Hubbard chains},journal={Science},volume={367},pages={186--189},year={2020}}

@article{Helson2023,
  author  = {Helson, Victor and Zwettler, Timo and
             Mivehvar, Farokh and Colella, Elvia and
             Roux, Kevin and Konishi, Hideki and
             Ritsch, Helmut and Brantut, Jean-Philippe},
  title   = {Density-wave ordering in a unitary Fermi gas
             with photon-mediated interactions},
  journal = {Nature},
  volume  = {618},
  pages   = {716--720},
  year    = {2023},
  doi     = {10.1038/s41586-023-06018-3}
}

@article{PhysRevX.15.021089,
  title = {Nonequilibrium Dynamics of Long-Range Interacting Fermions},
  author = {Zwettler, T. and Del Pace, G. and Marijanovic, F. and Chattopadhyay, S. and B{\"u}hler, T. and Halati, C.-M. and Skolc, L. and Tolle, L. and Helson, V. and Bolognini, G. and Fabre, A. and Uchino, S. and Giamarchi, T. and Demler, E. and Brantut, J. P.},
  journal = {Phys. Rev. X},
  volume = {15},
  issue = {2},
  pages = {021089},
  numpages = {13},
  year = {2025},
  month = {Jun},
  publisher = {American Physical Society},
  doi = {10.1103/PhysRevX.15.021089},
  url = {https://link.aps.org/doi/10.1103/PhysRevX.15.021089}
}

@article{PhysRevA.111.L051303,
  title = {Interaction shift of the Bose-Einstein condensation temperature in a dipolar gas},
  author = {Krstaji{\ifmmode \acute{c}\else \'{c}\fi{}}, Milan and Ku{\ifmmode \check{c}\else \v{c}\fi{}}era, Ji{\ifmmode \check{r}\else \v{r}\fi{}}{\'{\i}} and Hofer, Lucas R. and Lamb, Gavin and Juh{\'a}sz, P{\'e}ter and Smith, Robert P.},
  journal = {Phys. Rev. A},
  volume = {111},
  issue = {5},
  pages = {L051303},
  numpages = {5},
  year = {2025},
  month = {May},
  publisher = {American Physical Society},
  doi = {10.1103/PhysRevA.111.L051303},
  url = {https://link.aps.org/doi/10.1103/PhysRevA.111.L051303}
}

@article{Pastore:2019urn,
    author = "Pastore, Saori and Carlson, Joseph and Gandolfi, Stefano and Schiavilla, Rocco and Wiringa, Robert B.",
    title = "{Quasielastic lepton scattering and back-to-back nucleons in the short-time approximation}",
    eprint = "1909.06400",
    archivePrefix = "arXiv",
    primaryClass = "nucl-th",
    reportNumber = "LA-UR-19-29015",
    doi = "10.1103/PhysRevC.101.044612",
    journal = "Phys. Rev. C",
    volume = "101",
    number = "4",
    pages = "044612",
    year = "2020"
}

@article{Andreoli:2024ovl,
    author = "Andreoli, Lorenzo and King, Garrett B. and Pastore, Saori and Piarulli, Maria and Carlson, Joseph and Gandolfi, Stefano and Wiringa, Robert B.",
    title = "{Quantum Monte Carlo calculations of electron scattering from C12 in the short-time approximation}",
    eprint = "2407.06986",
    archivePrefix = "arXiv",
    primaryClass = "nucl-th",
    reportNumber = "LA-UR-24-26484",
    doi = "10.1103/PhysRevC.110.064004",
    journal = "Phys. Rev. C",
    volume = "110",
    number = "6",
    pages = "064004",
    year = "2024"
}

@article{Roggero:2019myu,
    title = {\href{https://doi.org/10.1103/PhysRevD.101.074038}{Quantum Computing for Neutrino-Nucleus Scattering}},
author = {Roggero, Alessandro and Li, Andy C. Y. and Carlson, Joseph and Gupta, Rajan and Perdue, Gabriel N.},
    journal = {Phys. Rev. D},
    volume = {101},
    number = {7},
    year = {2020}
}

@article{Andreoli:2021cxo,
    author = "Andreoli, Lorenzo and Carlson, Joseph and Lovato, Alessandro and Pastore, Saori and Rocco, Noemi and Wiringa, R. B.",
    title = "{Electron scattering on A=3 nuclei from quantum Monte Carlo based approaches}",
    eprint = "2108.10824",
    archivePrefix = "arXiv",
    primaryClass = "nucl-th",
    reportNumber = "FERMILAB-PUB-21-375-T, LA-UR-21-28417",
    doi = "10.1103/PhysRevC.105.014002",
    journal = "Phys. Rev. C",
    volume = "105",
    number = "1",
    pages = "014002",
    year = "2022"
}
\end{document}